\documentclass[twocolumn]{webofc}

\usepackage{paperstyle}
\usepackage{booktabs}
\usepackage{array}
\usepackage{tikz}
\usepackage{pgfplots}
\usepackage{sansmath}
\usepackage{hyperref}

\pgfplotsset{compat=1.18}
\usetikzlibrary{arrows.meta, calc}

\newcommand{\aspJudgeDeltaMax}{1.2}
\newcommand{\aspJudgeKappa}{0.93}
\newcommand{\aspLiveQuestionsCompops}{14}
\newcommand{\aspNoLimitGlm}{86}
\newcommand{\aspNoLimitLuna}{78}
\newcommand{\aspNoneMaxCompops}{12}
\newcommand{\aspNoneMaxCrab}{44}
\newcommand{\aspNoneMaxSubmit}{28}
\newcommand{\aspOneRoundGlm}{33}
\newcommand{\aspOneRoundLuna}{28}
\newcommand{\aspToolMaxCompops}{90}
\newcommand{\aspToolMaxCrab}{81}
\newcommand{\aspWindowQwenGainHi}{22}
\newcommand{\finalTxtAstraSolHi}{3}
\newcommand{\finalTxtAstraSolLo}{1}
\newcommand{\finalTxtCostAstraSol}{4}
\newcommand{\finalTxtDocsGlmGrep}{21}
\newcommand{\finalTxtGraphOpsGlm}{11}
\newcommand{\finalTxtGraphOpsHi}{5}
\newcommand{\finalTxtHybridGrepHi}{77}
\newcommand{\finalTxtHybridGrepLo}{55}
\newcommand{\finalTxtSolLunaHi}{14}
\newcommand{\finalTxtVecDefHi}{8}
\newcommand{\finalTxtVecDefLo}{3}
\newcommand{\sixTries}{5\xspace}  %

\title{Evaluating AI Assistants for Scientific Computing with Archi}

\author{%
  \firstname{Hasan} \lastname{Ozturk}\inst{1} \and
  \firstname{Jason} \lastname{Mohoney}\inst{2} \and
  \firstname{Antonio} \lastname{Battaglia}\inst{1} \and
  \firstname{Luca} \lastname{Lavezzo}\inst{1,2} \and
  \firstname{Pietro} \lastname{Lugato}\inst{1,2} \and
  \firstname{Krittin} \lastname{Phornsiricharoenphant}\inst{1,3} \and
  \firstname{Mariarosaria} \lastname{D'Alfonso}\inst{1,2} \and
  \firstname{Hsuan-Chi} \lastname{Liu}\inst{1} \and
  \firstname{Warren} \lastname{Nam}\inst{2} \and
  \firstname{Juan Pablo} \lastname{Salas}\inst{1,4} \and
  \firstname{Viphava} \lastname{Khlaisuwan}\inst{1,4} \and
  \firstname{Dmytro} \lastname{Kovalskyi}\inst{1,2} \and
  \firstname{Stefano} \lastname{Belforte}\inst{1,5} \and
  \firstname{Katy} \lastname{Ellis}\inst{1,6} \and
  \firstname{Tim} \lastname{Kraska}\inst{2} \and
  \firstname{Christoph} \lastname{Paus}\inst{1,2}
}
\institute{%
  CMS Collaboration, CERN, Geneva, Switzerland \and
  Massachusetts Institute of Technology, Cambridge, MA, USA \and
  Chulalongkorn University, Bangkok, Thailand \and
  University of Wisconsin-Madison, Madison, WI, USA \and
  INFN Sezione di Trieste, Trieste, Italy \and
  STFC, Rutherford Appleton Laboratory, Didcot, United Kingdom
}

\begin{document}
\abstract{%
AI agents are increasingly deployed for operations in scientific computing facilities, but how accurate they are, and which design choices matter, is rarely measured.
We evaluate agents built with Archi, an open-source framework for operational AI agents in scientific computing, across three deployments.
Two serve the CMS experiment at CERN, CMS Computing Operations and the CMS Remote Analysis Builder (CRAB), and one serves MIT's SubMIT Analysis Facility.
In each deployment, we consolidate internal sources such as tickets, documentation, code, and commit history into one knowledge base, and agents search the identical data through five retrieval interfaces, from grep to vector search and a knowledge graph.
We collect benchmarks of questions from real user traffic in each deployment, and grade the agents' answers, fact by fact, against expert-reviewed references.
We compare accuracy and cost of different models, retrieval interfaces, number of search rounds, pseudonymization, and access to live services.
The best setups state \aspToolMaxCrab--\aspToolMaxCompops\% of reference facts, driven by grounding in the knowledge base and live services.
We see no consistent difference in recall between the five retrieval interfaces.
Model choice matters more: even without the two smallest models, the best and the worst model differ by 6--16 points of recall.
Among the models we tested, the best open-weight ones match or beat every commercial one except the largest in recall, but make more errors.
This study provides quantitative evidence for selecting knowledge representations, models, and tools when building agents for scientific computing operations and balancing accuracy, privacy, and cost.
}

\maketitle

\section{Introduction}
\label{sec:intro}

The operation of scientific computing facilities generates a steady stream of technical questions from operators and researchers, such as why a dataset transfer stalled, which software release changed a service, or why a job failed at a specific site.
Answering these questions often requires combining documentation, past tickets, source code, commit history, and the live state of production services.
Because this information is spread across separate systems, changes daily, and stays internal to each collaboration, pretrained language models cannot answer most such questions on their own.
Collaborations are therefore deploying AI agents that can retrieve information and query services to provide answers.
We developed Archi~\cite{archi}, an open-source framework for such agents, now in use at Fermilab, at MIT, and in the CMS experiment at CERN's Large Hadron Collider (LHC). Similar assistants exist elsewhere in CMS~\cite{mallampalli2026mitra} and in two other LHC experiments, ATLAS~\cite{egan2026chatlas} and LHCb~\cite{lhcb_brain}.

Since operators may act on the answers from agents, teams deploying them need to know how reliable they are, and they face design questions which can affect accuracy: how to serve internal knowledge to the agent, whether a locally hosted open-weight large language model (LLM) can replace a commercial one, and how much accuracy extra spending on a model buys.
These questions matter even more as the goal shifts from operational assistant agents to fully automating tasks.
Our earlier study~\cite{archi} evaluated Archi in one deployment, CMS Computing Operations (CompOps), comparing several LLMs without retrieval, with a single retrieval pass, and in a multi-round agent loop, with experts and LLM judges rating whole answers.

\begin{figure*}[t]
\centering
\definecolor{figInk}{HTML}{0F172A}
\definecolor{figMuted}{HTML}{64748B}
\definecolor{figLine}{HTML}{CBD5E1}
\definecolor{figSlateBg}{HTML}{F8FAFC}
\definecolor{figSlateDark}{HTML}{1E293B}
\definecolor{figTeal}{HTML}{0F766E}
\definecolor{figTealBg}{HTML}{F0FDFA}
\definecolor{figTealBorder}{HTML}{99F6E4}
\definecolor{figAmber}{HTML}{B45309}
\definecolor{figAmberBg}{HTML}{FFFBEB}
\definecolor{figAmberBorder}{HTML}{FCD34D}
\definecolor{figBlue}{HTML}{1D4ED8}
\definecolor{figBlueBg}{HTML}{EFF6FF}
\definecolor{figBlueBorder}{HTML}{93C5FD}

\begin{tikzpicture}[
    >=Stealth,
    font=\sffamily\scriptsize,
    zone/.style={
        rounded corners=5pt,
        draw=figLine,
        fill=figSlateBg,
        line width=0.7pt
    },
    archizone/.style={
        rounded corners=5pt,
        draw=figTeal!45,
        fill=figTealBg!45,
        line width=0.8pt
    },
    srccard/.style={
        rounded corners=3pt,
        draw=figLine,
        fill=white,
        line width=0.65pt,
        minimum width=2.66cm,
        minimum height=0.60cm,
        inner sep=0pt
    },
    livecard/.style={
        rounded corners=3pt,
        draw=figAmber!60,
        fill=figAmberBg,
        line width=0.7pt,
        align=center,
        inner sep=3pt
    },
    pill/.style={
        rounded corners=2.5pt,
        draw=figTeal!45,
        fill=white,
        line width=0.6pt,
        minimum width=3.06cm,
        minimum height=0.40cm,
        align=center,
        text=figInk,
        inner sep=2pt
    },
    agentbox/.style={
        rounded corners=4pt,
        draw=figBlue!70,
        fill=figBlueBg,
        line width=0.85pt,
        align=center,
        inner sep=5pt
    },
    iobox/.style={
        rounded corners=3pt,
        draw=figLine,
        fill=white,
        line width=0.7pt,
        align=center,
        text=figInk,
        minimum width=2.76cm,
        minimum height=0.50cm,
        inner sep=3pt
    },
    mcpbar/.style={
        rounded corners=3.5pt,
        draw=figSlateDark,
        fill=figSlateDark,
        line width=0.7pt
    },
    arr/.style={->, line width=0.7pt, draw=figMuted},
    biarr/.style={<->, line width=0.7pt, draw=figMuted},
    lbl/.style={font=\sffamily\tiny, text=figMuted}
]

\draw[zone] (0.00, 0.15) rectangle (3.06, 4.15);
\node[font=\sffamily\scriptsize\bfseries, text=figInk, anchor=south west] at (0.08, 4.19) {Environment};

\node[lbl, anchor=west] at (0.20, 3.92) {OPERATIONAL SOURCES};

\node[srccard] (src_tickets) at (1.53, 3.45) {};
\begin{scope}[shift={(0.45, 3.45)}]
    \draw[draw=figTeal, fill=figTealBg, rounded corners=1.2pt, line width=0.55pt] (-0.14,-0.11) rectangle (0.14,0.11);
    \draw[figTeal, line width=0.5pt] (-0.08, 0.04) -- (0.08, 0.04) (-0.08, -0.03) -- (0.03, -0.03);
\end{scope}
\node[anchor=west, align=left, text=figInk, inner sep=0pt] at (0.70, 3.45) {\textbf{Tickets}\\[-1pt]{\tiny\color{figMuted} JIRA, GitHub, Redmine}};

\node[srccard] (src_docs) at (1.53, 2.80) {};
\begin{scope}[shift={(0.45, 2.80)}]
    \draw[draw=figTeal, fill=figTealBg, line width=0.55pt] (-0.10,-0.13) -- (0.10,-0.13) -- (0.10,0.06) -- (0.03,0.13) -- (-0.10,0.13) -- cycle;
    \draw[figTeal, line width=0.45pt] (0.03,0.13) -- (0.03,0.06) -- (0.10,0.06);
    \draw[figTeal, line width=0.45pt] (-0.06,0.01) -- (0.06,0.01) (-0.06,-0.05) -- (0.06,-0.05);
\end{scope}
\node[anchor=west, align=left, text=figInk, inner sep=0pt] at (0.70, 2.80) {\textbf{Docs}\\[-1pt]{\tiny\color{figMuted} Wikis, guides}};

\node[srccard] (src_code) at (1.53, 2.15) {};
\begin{scope}[shift={(0.45, 2.15)}]
    \draw[figBlue, line width=0.65pt] (-0.07,-0.11) -- (-0.07,0.11);
    \draw[figBlue, line width=0.65pt] (-0.07,-0.04) .. controls (0.07,-0.04) and (0.07,0.02) .. (0.07,0.08);
    \fill[figBlue] (-0.07,0.11) circle (0.034) (-0.07,-0.11) circle (0.034) (0.07,0.08) circle (0.034);
\end{scope}
\node[anchor=west, align=left, text=figInk, inner sep=0pt] at (0.70, 2.15) {\textbf{Code \& Git}\\[-1pt]{\tiny\color{figMuted} Repos, commits}};

\draw[figLine, line width=0.5pt] (0.20, 1.66) -- (2.86, 1.66);
\node[lbl, anchor=west] at (0.20, 1.46) {LIVE INFRASTRUCTURE};

\node[livecard, minimum width=2.66cm, minimum height=0.92cm] (livesrc) at (1.53, 0.78) {};
\begin{scope}[shift={(0.45, 0.78)}]
    \draw[draw=figAmber, fill=white, rounded corners=0.8pt, line width=0.55pt] (-0.13, 0.06) rectangle (0.13, 0.16);
    \draw[draw=figAmber, fill=white, rounded corners=0.8pt, line width=0.55pt] (-0.13,-0.05) rectangle (0.13, 0.05);
    \draw[draw=figAmber, fill=white, rounded corners=0.8pt, line width=0.55pt] (-0.13,-0.16) rectangle (0.13,-0.06);
    \fill[figAmber] (0.08,0.11) circle (0.02) (0.08,0.00) circle (0.02) (0.08,-0.11) circle (0.02);
\end{scope}
\node[anchor=west, align=left, text=figInk, inner sep=0pt] at (0.70, 0.78) {\textbf{Live Services}\\[-1pt]{\tiny\color{figMuted} Rucio, DBS, CRAB}\\[-1pt]{\tiny\color{figMuted} production APIs}};

\draw[archizone] (3.52, 0.15) rectangle (12.76, 4.15);
\node[font=\sffamily\scriptsize\bfseries, text=figTeal, anchor=south west] at (3.60, 4.19) {Archi};

\coordinate (f_tl) at (3.84, 3.46);
\coordinate (f_bl) at (3.84, 2.14);
\coordinate (f_tr) at (4.46, 2.98);
\coordinate (f_br) at (4.46, 2.62);
\coordinate (f_sr) at (4.78, 2.98);
\coordinate (f_sb) at (4.78, 2.62);

\filldraw[fill=figTeal!12, draw=figTeal!80, line width=0.75pt, line join=round]
    (f_tl) -- (f_tr) -- (f_sr) -- (f_sb) -- (f_br) -- (f_bl) -- cycle;
\filldraw[fill=white, draw=figTeal!80, line width=0.65pt] (3.84, 2.80) ellipse (0.085cm and 0.66cm);
\node[lbl, anchor=north] at (4.28, 2.02) {ingest};

\draw[arr] (src_tickets.east) -- (3.74, 3.30);
\draw[arr] (src_docs.east) -- (3.73, 2.80);
\draw[arr] (src_code.east) -- (3.74, 2.30);

\def\cx{6.00}
\def\cy{2.80}
\def\rx{0.78}
\def\ry{0.20}
\def\ch{0.62}

\fill[figTeal!10] (\cx-\rx, \cy-\ch) -- (\cx-\rx, \cy+\ch) arc (180:360:\rx cm and \ry cm) -- (\cx+\rx, \cy-\ch) arc (360:180:\rx cm and \ry cm) -- cycle;
\draw[figTeal!85, line width=0.8pt] (\cx-\rx, \cy+\ch) -- (\cx-\rx, \cy-\ch) arc (180:360:\rx cm and \ry cm) -- (\cx+\rx, \cy+\ch);
\filldraw[fill=white, draw=figTeal!85, line width=0.8pt] (\cx, \cy+\ch) ellipse (\rx cm and \ry cm);

\node[align=center, font=\sffamily\scriptsize\bfseries, text=figInk] at (\cx, \cy-0.16) {Knowledge\\Base\\[-1pt]{\tiny\mdseries\color{figMuted}(Akmon)}};
\node[lbl, anchor=north] at (\cx, \cy-\ch-\ry-0.06) {versioned snapshot};

\draw[arr] (4.78, 2.80) -- (\cx-\rx-0.02, 2.80);

\node[draw=figTeal!75, line width=0.75pt, rounded corners=4pt, fill=white,
      minimum width=3.44cm, minimum height=1.10cm, align=center, inner sep=3pt] (ifbox) at (9.30, 2.80) {%
    {\color{figInk}\textbf{Retrieval Tools}}\\[1pt]
    {\tiny\color{figMuted} vector search, grep, vector search + grep,}\\[-1pt]
    {\tiny\color{figMuted} knowledge graph, or sandboxed shell}
};

\draw[arr] (\cx+\rx+0.02, 2.80) -- node[above=2pt, lbl] {expose} (ifbox.west);

\node[livecard, minimum width=3.44cm, minimum height=0.74cm] (livetools) at (9.30, 0.78) {%
    {\color{figInk}\textbf{Live Tools}}\\[-1pt]{\tiny\color{figMuted} read-only state queries}
};

\draw[arr] (livesrc.east) -- node[above=2pt, lbl] {read-only API} (livetools.west);

\node[mcpbar, minimum width=0.56cm, minimum height=3.60cm] (mcp) at (12.26, 2.15) {};
\node[rotate=90, font=\sffamily\scriptsize\bfseries, text=white] at (mcp.center) {MCP Interface};

\draw[biarr] (ifbox.east) -- node[above=2pt, lbl] {1 active} (mcp.west |- ifbox.east);
\draw[biarr] (livetools.east) -- (mcp.west |- livetools.east);

\draw[zone] (13.78, 0.15) rectangle (16.92, 4.15);
\node[font=\sffamily\scriptsize\bfseries, text=figBlue, anchor=south west] at (13.86, 4.19) {Client Agent};

\node[iobox] (question) at (15.35, 3.62) {\textbf{User Question}};

\node[agentbox, minimum width=2.76cm, minimum height=1.30cm] (agent) at (15.35, 2.30) {};
\node[font=\sffamily\scriptsize\bfseries, text=figInk] at (15.35, 2.62) {LLM Agent};
\node[rounded corners=2.5pt, draw=figBlue!45, fill=white, line width=0.55pt,
      minimum width=2.24cm, minimum height=0.44cm, font=\sffamily\tiny\bfseries, text=figBlue]
      at (15.35, 2.10) {Evaluated LLM};

\node[iobox] (answer) at (15.35, 1.00) {\textbf{Answer}};

\node[lbl, align=center] at (15.35, 0.42) {Open WebUI, MCP client,\\or eval harness};

\draw[arr] (question.south) -- (agent.north);
\draw[arr] (agent.south) -- (answer.north);

\draw[arr, draw=figBlue!85, line width=0.8pt]
    ($(agent.west)+(0, 0.30)$) to[bend right=16] node[above=1.5pt, font=\sffamily\tiny, text=figBlue] {tool call} ($(mcp.east |- agent.west)+(0, 0.30)$);
\draw[arr, draw=figBlue!85, line width=0.8pt]
    ($(mcp.east |- agent.west)+(0, -0.30)$) to[bend right=16] node[below=1.5pt, font=\sffamily\tiny, text=figBlue] {result} ($(agent.west)+(0, -0.30)$);
\node[lbl, align=center] at ($(mcp.east)!0.5!(agent.west)$) {multi-round\\loop};

\end{tikzpicture}\par
\caption{Archi's decoupled architecture. Akmon consolidates the operational sources into one knowledge base, which
Archi serves through five retrieval interfaces over identical data. Each evaluation setup uses one of these interfaces.
In a multi-round loop, an LLM calls the active interface and the read-only live tools over MCP.}
\label{fig:archi-agent}
\end{figure*}
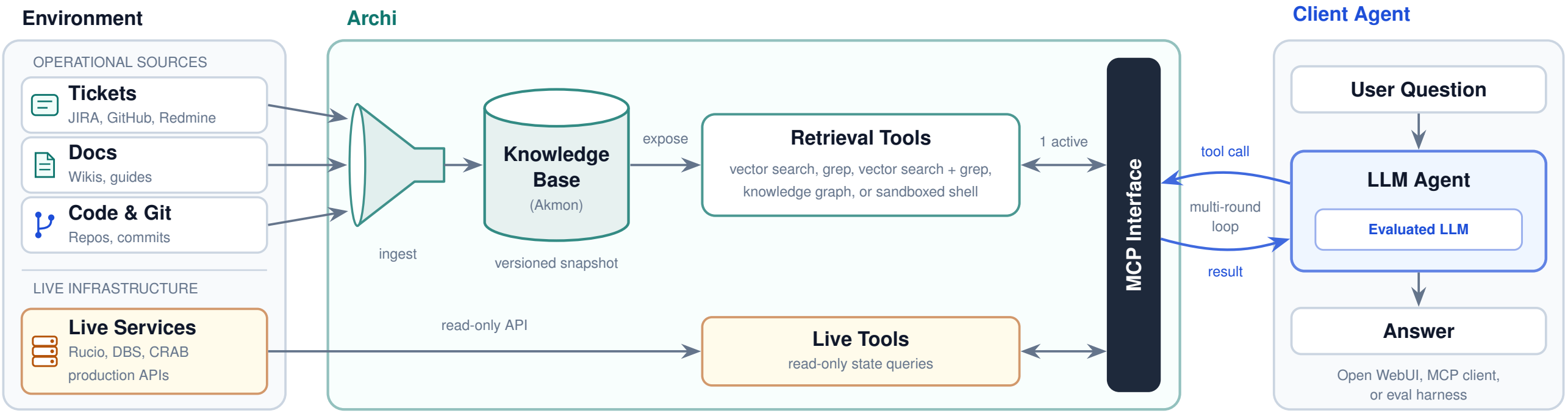

In this paper, we evaluate agents in the Archi framework in three active deployments: CompOps, the CMS Remote Analysis Builder (CRAB)~\cite{crab}, and MIT's SubMIT Analysis Facility~\cite{Acosta:2938946}.
For each deployment, we build a knowledge base from its tickets, documentation, code, and commit history, and serve it through five retrieval interfaces over identical data (vector search, grep, vector search + grep, a knowledge graph, and a sandboxed shell), alongside read-only tools to read live services over the Model Context Protocol (MCP)~\cite{mcp}.
For each deployment, we also build a benchmark of real user questions with expert-reviewed reference answers split into individual facts.
We then run a shared, fact-level offline evaluation across more than 100 configurations to isolate the effects on accuracy and cost of the retrieval interface, model choice, and access to live tools.
Additional studies measure the impact of multi-round search, the embedding model, the agent harness, and pseudonymization.
Since the three deployments differ in users, corpora, and services, running the same evaluation in all three shows which findings are common to all deployments and may be generalized to other scientific computing facilities.

We find that agents grounded in a deployment's knowledge base and live services answer most operational questions, stating up to \aspToolMaxCompops\% of reference facts.
The remaining gap lies mostly in how reliably agents search and report facts rather than in missing data.
How the knowledge base is served matters little: neither vector search nor a dedicated knowledge graph shows a consistent difference from agents searching plain files with grep.
Among grounded setups, the model has the largest effect, and open-weight models served through CERN come close to commercial ones in recall at no API cost, though they make more errors.
Section~\ref{sec:results} presents these findings in turn, and Section~\ref{sec:discussion} discusses what they mean for deploying agents and, eventually, for automating operations.

\section{Related work}
\label{sec:related}

\paragraph{Retrieval interfaces for agents.}
Prior work compares vector retrieval~\cite{rag}, graph-based retrieval~\cite{graphrag,peng2026graphragsurvey}, and lexical search, mostly on public benchmarks.
Studies find that graph-based RAG often matches or underperforms vector search on simple factual questions and
helps mainly on multi-hop questions~\cite{han2025ragvsgraphrag,xiang2026whengraphs,gutierrez2025hipporag2}.
On support tickets, however, a knowledge graph built from past issues beats chunk-based vector retrieval~\cite{xu2024kgcustomerservice}.
Recent evaluations also find that agents searching raw files with grep and other shell tools often do at least as well
as vector retrieval~\cite{sen2026grep,li2026dci}.
Others find that semantic retrieval still helps agents, on a fixed-corpus deep-research benchmark~\cite{chen2025browsecompplus} and on codebase questions~\cite{cursor2025semsearch}.
Unlike these studies, which use public datasets or LLM-extracted graphs, we build one deterministic knowledge base from each deployment's primary records, most of which are private. We serve it through all five interfaces and test on real operational questions.

\paragraph{Assistants in physics and IT.}
AI assistants now serve both high-energy physics collaborations and IT operations teams.
In high-energy physics, retrieval-augmented assistants answer documentation and analysis questions at
ATLAS~\cite{egan2026chatlas}, CMS~\cite{mallampalli2026mitra}, and LHCb~\cite{lhcb_brain}.
The PanDA workload management system, developed for ATLAS, also exposes its services to AI clients as MCP
tools~\cite{nilsson2026pandamcp}.
Evaluations on physics knowledge use automatically generated questions~\cite{egan2026chatlas,mcgreivy2025seeingforest} or compare against a single keyword-search baseline~\cite{mallampalli2026mitra}.
Outside physics, benchmarks for cloud and IT operations test agents in environments with injected
faults~\cite{chen2025aiopslab,jha2025itbench}, and root-cause studies use past cloud
incidents~\cite{ahmed2023rootcause,chen2024rcacopilot}.
Our study complements both lines of work by grading answers to real user questions in three active scientific
computing deployments, isolating the effects of each design choice.

\section{Archi, knowledge bases, and retrieval interfaces}
\label{sec:archi}

Archi\footnote{\url{https://github.com/archi-physics/archi}}~\cite{archi} serves its knowledge base and live tools over MCP, separately from the agent loop (Figure~\ref{fig:archi-agent}), so we can change the model, the retrieval interface, and the live tools independently.
Rather than letting an agent query scattered wikis, ticket trackers, and code repositories directly, Archi uses our knowledge base engine, Akmon\footnote{\url{https://github.com/mitdbg/akmon}}, to consolidate a deployment's operational sources into one knowledge base.

Users reach the knowledge base and live tools through Archi's chat interface (built on Open WebUI), any external
MCP-compatible client, or the shared evaluation harness used here.
In every client, an LLM runs a multi-round loop that chooses tools, inspects returned results, and issues follow-up
queries before writing a final answer.

\subsection{Knowledge base}
\label{sec:kb}

Akmon consolidates each deployment's sources into one knowledge base, which it stores natively as a graph.
One deterministic reader per source type ingests the primary records: tickets, documentation pages, source files, and
git commits.
Each record becomes a node that keeps its full text and the native fields of its source, such as a ticket's status and
assignee or a commit's repository and date.
Akmon derives structural links directly from source metadata instead of asking an LLM to extract entities from plain
text~\cite{graphrag}.
These links record, for example, which files a commit changed and which tickets a ticket cites.

\begin{table*}[t]
\centering
\caption{Summary of the three Archi deployments evaluated in this study.}
\label{tab:deployments}
\small
\renewcommand{\arraystretch}{1.15}
\begin{tabular}{@{}l *{3}{>{\raggedright\arraybackslash}p{0.27\textwidth}}@{}}
\toprule
 & \textbf{CompOps} & \textbf{CRAB} & \textbf{SubMIT} \\
\midrule
Archi users & 15 operators & 5 operators & 3 system administrators \\
Sources & $\sim$77k tickets (10 projects), $\sim$1k docs, 18 repos ($\sim$81k commits) & $\sim$2.2k CRAB GitHub issues and PRs, 283 TWiki and 26 web pages, 23 repos ($\sim$70k commits) & $\sim$2.5k Redmine tickets, 59 guide and 20 site pages, $\sim$500 scripts \\
Private data & All except part of the code & None except live tool replies& All except user guide, site pages \\
Akmon graph & $>$630k nodes, 1.2M links & $\sim$540k nodes, 1.6M links & $\sim$3.2k nodes, 177 links \\
Exported text & 0.3\,GB & 0.17\,GB & 10\,MB \\
Live tools & Rucio~\cite{rucio}, DBS~\cite{dbs} & CRAB, Rucio, DBS, CMS monitoring~\cite{cms-monitoring}, Site Status & None \\
Benchmark & 42 questions, 225 facts
& 58 questions, 143 facts
& 27 questions, 75 facts \\
\bottomrule
\end{tabular}
\end{table*}

To give every retrieval interface identical data, we export each record from Akmon as a plain-text file.
The knowledge graph interface queries Akmon's graph itself.
The other four interfaces work from the exported files: vector search builds its own index from them, grep and the
shell search them directly, and vector search + grep does both (Section~\ref{sec:interfaces}).

\subsection{Retrieval interfaces and live tools}
\label{sec:interfaces}

Each retrieval interface gives the agent a different way to search the same records, and every interface lets it read
whole documents:

\begin{itemize}
\item \textbf{Vector search:} Chunks and indexes the exported files with dense embeddings and searches them by
semantic similarity. Qwen3-Embedding-4B~\cite{zhang2025qwen3embeddingadvancingtext} is used by default.
\item \textbf{Grep:} Runs literal substring or regular-expression searches over the exported files.
\item \textbf{Vector search + grep:} Offers both searches over the same files.
\item \textbf{Knowledge graph:} Queries Akmon's structured knowledge graph directly through seven tools:
\texttt{search} (word, literal, or field lookup), \texttt{inspect} (read a record or a whole document),
\texttt{expand} (follow links to related records), \texttt{filter} (select records by field, such as status or date),
\texttt{map} (list chosen fields for many records), \texttt{aggregate} (count records by field), and \texttt{run}
(chain up to eight of these calls in one).
\item \textbf{Sandboxed shell:} Mounts the exported files read-only inside an isolated, network-free shell, where the
agent can use standard command-line tools (\texttt{grep}, \texttt{find}, \texttt{cat}, etc.).
\end{itemize}

For questions about the current state of services, Archi also serves read-only live tools for each deployment over MCP,
alongside the active retrieval interface.
These tools query production services, such as data-management and job-monitoring APIs, without changing their state.

\section{Archi deployments}
\label{sec:deployments}

Table~\ref{tab:deployments} summarizes the three Archi deployments.

\subsection{CMS Computing Operations}
\label{sec:compops-deployment}

CompOps runs the offline computing chain of CMS and uses Archi as its production chat assistant~\cite{archi}.
By mid-October 2026, 25 people had sent over 1,400 messages, with 10 to 15 active users each month inside a core team
of roughly 15 operators.
Operators ask mostly about data management, followed by workflow management, site status, live dataset and storage
lookups, and failed-job debugging.

\subsection{CMS Remote Analysis Builder}
\label{sec:crab-deployment}

CRAB~\cite{crab3} lets physicists run their own analysis code on CMS data distributed across the Worldwide LHC
Computing Grid (WLCG)~\cite{wlcg}.
It serves about 300 physicists a month, runs about 70,000 jobs at a time, and accounts for 20--30\% of the CPU used by
CMS.
Users ask mostly about failed analysis jobs, whose cause may already be explained in the documentation, code, and earlier support threads, or can be inferred from the live state of the system.
Archi has been in pre-production since July 2026, used by five CRAB operators, and will be released to  physicists once its sources and tools cover more of the recurring failures.
Much of CRAB's operational knowledge is in GitHub issues and pull requests, where experts discuss incidents and design
decisions.

\subsection{MIT SubMIT Analysis Facility}
\label{sec:submit-deployment}

The SubMIT Analysis Facility~\cite{Acosta:2938946} provides computing resources for roughly 1,000 researchers in the MIT Physics Department, and Archi has been deployed to draft help-desk replies for its system administrators since 2023.
SubMIT counts over 80 active users per month, who ask about accounts and access, storage, batch computing, software and environments, and infrastructure.
Agents use no live tools here, so SubMIT tests static help-desk support only.

\section{Methodology}
\label{sec:methodology}

We evaluate all three deployments offline with one shared protocol, each on its own questions, knowledge base, and live tools, so scores are compared strictly within a deployment.

\subsection{Questions and reference answers}
Benchmark questions come from real operational requests: they are drawn from operators' requests in CompOps, support threads in CRAB, and help-desk tickets in SubMIT.
Domain experts select a set of questions representative of the issues received by human operators.
They keep 42 of 205 candidates in CompOps, 58 of 297 support threads in CRAB, and 27 of 500 help-desk tickets in SubMIT.
Most dropped questions are duplicates or lack a documented or checkable answer, so absolute recall describes answerable questions rather than every incoming request.

For most questions, an LLM (Claude Opus~5.5 or a locally hosted Qwen model) drafts a reference answer from primary evidence, and for the rest the experts write it themselves or compute it from the data.
Each answer is split into individual `facts' that can be checked on their own, and the experts then verify every fact and approve every correction and addition.
In CompOps, the review records show that 54\% of the final facts were edited, 30\% were kept as drafted, and 16\% were added, while 32 drafted facts were removed.
The knowledge graph, which the drafting LLM partly used, shows no advantage on drafted facts (\(-0.2\) points against the other interfaces, 95\% CI \(-2.1\) to \(+1.9\)).
In all three deployments, the knowledge base excludes the ticket or thread that each question came from but is not cut off at each question's date, so later records may still reveal an answer.
In CompOps, only 2 of the 225 facts appear solely in records written after their question.
Not crediting facts that an answer drew only from such later records lowers recall by 0.5 points on average.

\subsection{Setups and models}
A setup is a model plus any tools it is given to search the knowledge base through one of the five interfaces (Section~\ref{sec:interfaces}) or to read the deployment's live services.
We evaluate the setups across three axes.
First, the sources the agent can access: none (plain model only), the knowledge base, the live tools, or both.
Second, the retrieval interface through which the knowledge base is served.
Third, the model itself.
Further studies vary the number of tool rounds, pseudonymization, the embedding model, whole-document reads, the agent harness, and the context space kept free for the answer.

We evaluate three commercial OpenAI models of increasing size at medium
reasoning effort, and four open-weight models served through CERN's AI gateway
(Table~\ref{tab:models}).

\begin{table}[t]
\centering
\caption{Models evaluated and the deployments that run them (C: CompOps,
R: CRAB, S: SubMIT). A dash means the host does not disclose the weight bits.}
\label{tab:models}
\footnotesize
\setlength{\tabcolsep}{3.5pt}
\begin{tabular*}{\columnwidth}{@{\extracolsep{\fill}}llllccc@{}}
\toprule
Model & Hosting & Weight bits & Context & C & R & S \\
\midrule
gpt-6-luna      & OpenAI & --      & $\sim$1M & \checkmark & \checkmark & \checkmark \\
gpt-6-sol       & OpenAI & --      & $\sim$1M & \checkmark & \checkmark &            \\
gpt-6-astra     & OpenAI & --      & $\sim$1M & \checkmark &            &            \\
glm-5.3-flash   & CERN   & 4-bit   & $\sim$1M & \checkmark & \checkmark & \checkmark \\
qwen3.8-27b     & CERN   & 16-bit  & 131k    & \checkmark & \checkmark & \checkmark \\
gemma-4-12b     & CERN   & 4-bit   & 131k    & \checkmark & \checkmark & \checkmark \\
MiMo-V2.6-Flash & Google & --      & $\sim$1M & \checkmark &            &            \\
\bottomrule
\end{tabular*}
\end{table}

All models run in our evaluation harness\footnote{\url{https://github.com/archi-physics/archi-eval}}, a lightweight ReAct-style loop~\cite{yao2023react} that alternates model reasoning with tool calls.
All setups share one system prompt, in which only the name of the deployment and the description of the available tools change.
The prompt asks for complete answers that cover every relevant fact found and for the model to state when it cannot find the answer rather than to guess.
Each try may make up to 50 tool calls, after which the model must answer.
We run every question \sixTries{} times per setup to measure run-to-run variance.

To check that results do not depend on our harness, we reran the CompOps shell and graph setups with gpt-6-luna in OpenAI's Codex CLI, keeping everything else identical; Codex differs from our harness in its agent loop, base instructions, shell, context compaction, and lack of a tool-call limit.
The resulting recall did not differ significantly from a same-day rerun in our harness (81.8\% vs.\ 82.5\% in shell, 80.8\% vs.\ 79.4\% in graph), at similar cost, with Codex making more model calls but fewer tool calls per answer.

\subsection{Judge and metrics}
\label{sec:judge}
An LLM judge~\cite{llmjudge}, gpt-6-luna at highest reasoning effort, checks each reference fact against the model's answer and labels it stated, not mentioned, or contradicted.
Appendix~\ref{app:example} shows one example question with its facts and a graded answer.
Acknowledging missing information never counts as a contradiction.
Judging each fact on its own makes grading more consistent than giving a whole answer one score~\cite{krishna2023longeval}.
We chose gpt-6-luna for its low cost and close agreement with larger judges: gpt-6-luna, gpt-6-astra, and Claude Opus~5.5 agreed pairwise on 94--96\% of fact verdicts (Cohen's $\kappa$ = 0.89--0.93~\cite{cohen}).
On recall, none favored answers from its own model family, but gpt-6-luna found contradictions in fewer gpt-6 answers than Claude Opus~5.5 did (40 vs.\ 53 of 357), so the contradiction rates of the gpt-6 models may be somewhat understated.
Grading the answers of six CompOps runs a second time with the same judge changed recall by at most \aspJudgeDeltaMax{} points ($\kappa = \aspJudgeKappa$).

Fact recall, our main completeness score, follows the nugget recall of the Text REtrieval Conference (TREC) RAG track~\cite{pradeep2025nugget}: it averages the share of stated reference facts over the \sixTries{} tries of each question and then across questions, scoring failed tries (errors, timeouts, or context overflows) as zero.
The contradiction rate, our main error score, is the share of answered tries that contradict at least one reference fact; failed tries are excluded, so frequent failures lower recall but not the contradiction rate.
We also record API cost at list prices for commercial models, and prompt and completion tokens over all tool rounds.

The judge cannot see false statements outside the reference facts, which we call off-reference errors.
To estimate how common they are, Claude Opus~5.5 agents, blind to the model, checked 150 random CompOps answers, 30 from each of the five larger models.
They compared about 3,800 statements with the tool replies and the knowledge base, and flagged 151 as possibly false. A second Claude Opus 5.5 pass over these confirmed 120 as errors.
An operator independently judged 55 of the 151 as right or wrong and agreed with Claude on 47 (85\%).
Because most of the sampled statements are errors, agreement by chance is high, and Cohen's $\kappa$ is only 0.47.
After reading Claude's reasons, the operator accepted its verdict on 5 of the 8 others.

\begin{figure*}[t]
\centering
\input{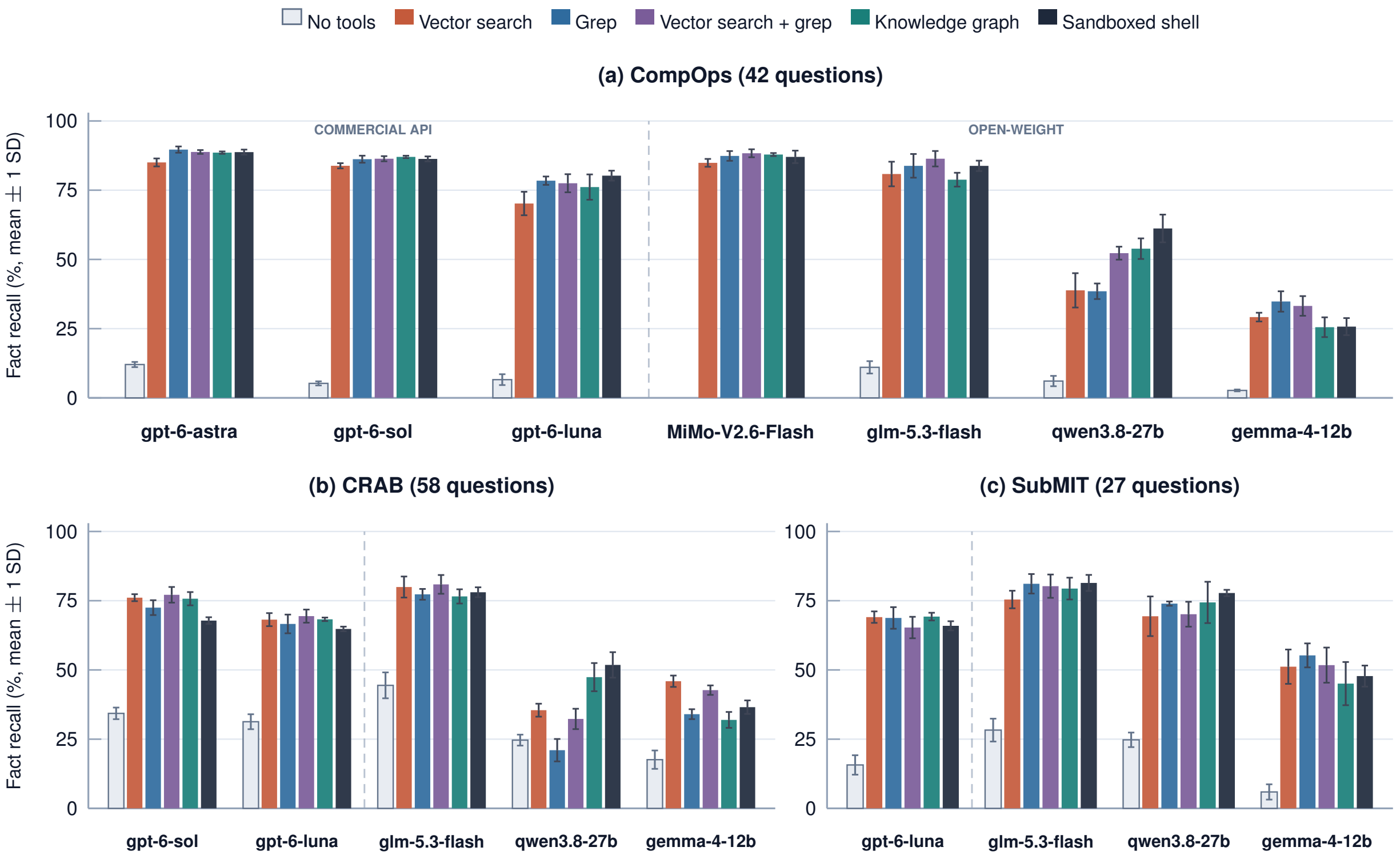}\par
\caption{Fact recall of every model and setup in (a)~CompOps, (b)~CRAB, and (c)~SubMIT. Every setup except no tools also has the live tools of the deployment (none in SubMIT). Commercial models are left of the dashed divider and open-weight models right of it.}
\label{fig:results}
\end{figure*}

\subsection{Pseudonymization}
The knowledge base contains personal identifiers such as names, usernames, and email addresses, which should not reach external endpoints. Removing them outright would make some questions unanswerable, such as who handles a ticket. Model and judge calls therefore pass through a pseudonymizing relay~\cite{chen2023has,serenari2025lopsided}.
It detects personal identifiers from the context of each occurrence, replaces them with consistent placeholders, and
restores them in replies and tool calls.
In an audit of 800 corpus passages and tool replies, glm-5.3-flash labeled 1,265 mentions of people, of which only 38 (3\%) stayed visible after the relay.
All main setups run through this relay, so that every comparison shares the same conditions. As a separate study, the CERN-hosted models also run without it to measure its recall cost.

\subsection{Statistical comparison}
\label{sec:stats}
We report two kinds of uncertainty: run-to-run variance and sampling error over questions.
First, our figures plot the mean and standard deviation across the \sixTries{} passes of each setup, where each pass answers every question once.
Second, to compare two setups over finite question sets, we compute paired 95\% confidence intervals by percentile
bootstrap over questions (10,000 draws)~\cite{efron,koehn2004significance},  resampling questions with each
question's recall averaged over its tries.
Full per-setup 95\% intervals are given in Appendix~\ref{app:full-results}, and the paired intervals in Appendix~\ref{app:paired}.
Whenever the paired 95\% confidence interval of the difference between two setups includes zero, we call the
difference not significant.
This does not show that the two setups are equal: the intervals span about $\pm$3 points in CompOps, $\pm$4 in CRAB,
and $\pm$6 in SubMIT, so smaller gaps stay unresolved.
We do not correct for multiple comparisons: a few isolated significant differences are expected by chance, so we draw conclusions only from differences that are consistent across models or deployments.

\section{Results}
\label{sec:results}

Figure~\ref{fig:results} gives the fact recall of every model and setup in the three deployments.

\subsection{Grounded agents answer most questions}
\label{sec:res-grounding}
\label{sec:res-need}
\label{sec:res-tools}
\label{sec:res-live}
\label{sec:res-agent}

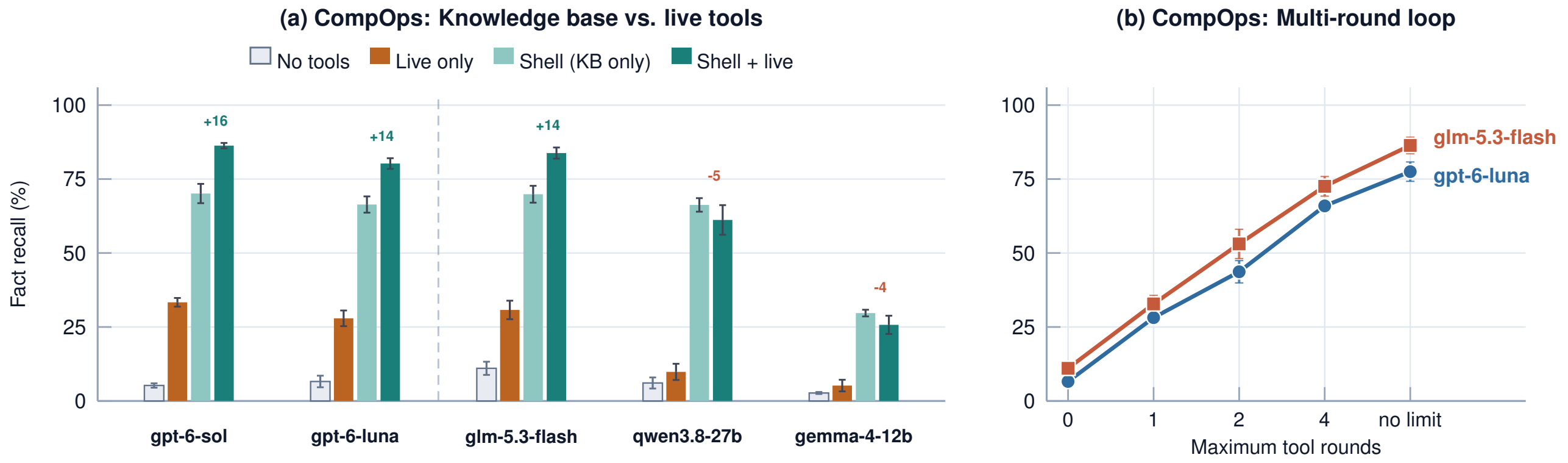
\begin{figure*}[t]
\centering
\definecolor{figInk}{HTML}{0F172A}
\definecolor{figMuted}{HTML}{64748B}
\definecolor{figAxis}{HTML}{94A3B8}
\definecolor{figLine}{HTML}{E2E8F0}
\definecolor{figBand}{HTML}{F8FAFC}
\definecolor{cNone}{HTML}{CBD5E1}
\definecolor{cNoneEdge}{HTML}{64748B}
\definecolor{cVec}{HTML}{C45A3B}
\definecolor{cGrep}{HTML}{2F6B9E}
\definecolor{cHyb}{HTML}{7A5C99}
\definecolor{cGraph}{HTML}{1A7F79}
\definecolor{cGraphLt}{HTML}{8EC7C2}
\definecolor{cShell}{HTML}{1E293B}
\definecolor{cLive}{HTML}{B45309}

\begin{tikzpicture}
\sansmath

\begin{scope}[shift={(0.75cm,0cm)}]
\begin{axis}[
  ybar=1.2pt,
  bar width=6.0pt,
  name=axA,
  width=9.2cm, height=3.4cm, scale only axis,
  xmin=0.45, xmax=5.55, ymin=0, ymax=106,
  ymajorgrids=true, major grid style={draw=figLine, line width=0.45pt},
  axis lines*=left, axis line style={draw=figAxis, line width=0.6pt},
  tick style={draw=figAxis, line width=0.5pt},
  xtick={1,2,3,4,5},
  xticklabels={gpt-6-sol,gpt-6-luna,glm-5.3-flash,qwen3.8-27b,gemma-4-12b},
  xticklabel style={font=\sffamily\fontsize{6.4}{7.4}\selectfont\bfseries, text=figInk, yshift=-1pt},
  xtick style={draw=none},
  ytick={0,25,50,75,100},
  yticklabel={\sffamily\scriptsize\color{figInk}\pgfmathprintnumber{\tick}},
  label style={font=\sffamily\scriptsize, text=figInk},
  title style={font=\sffamily\footnotesize\bfseries, text=figInk, yshift=8pt},
  title={(a) CompOps: Knowledge base vs. live tools},
  ylabel={Fact recall (\%)},
  clip=false,
]
\draw[figAxis, densely dashed, line width=0.55pt, opacity=0.65] (axis cs:2.5,0) -- (axis cs:2.5,102);

\addplot+[fill=cNone!45, draw=cNoneEdge, line width=0.45pt, mark=none, error bars/.cd, y dir=both, y explicit, error bar style={color=figMuted, line width=0.6pt}, error mark options={rotate=90, mark size=1.05pt, line width=0.55pt, color=figMuted}] coordinates {
  (1, 5.23) +- (0, 0.74)
  (2, 6.58) +- (0, 1.96)
  (3, 11.03) +- (0, 2.23)
  (4, 6.07) +- (0, 1.87)
  (5, 2.69) +- (0, 0.34)
};
\addplot+[fill=cLive!90, draw=none, mark=none, error bars/.cd, y dir=both, y explicit, error bar style={color=figInk!80, line width=0.6pt}, error mark options={rotate=90, mark size=1.05pt, line width=0.55pt, color=figInk!80}] coordinates {
  (1, 33.34) +- (0, 1.47)
  (2, 27.93) +- (0, 2.65)
  (3, 30.76) +- (0, 3.13)
  (4, 9.83) +- (0, 2.74)
  (5, 5.20) +- (0, 1.96)
};
\addplot+[fill=cGraphLt, draw=none, mark=none, error bars/.cd, y dir=both, y explicit, error bar style={color=figInk!80, line width=0.6pt}, error mark options={rotate=90, mark size=1.05pt, line width=0.55pt, color=figInk!80}] coordinates {
  (1, 70.11) +- (0, 3.26)
  (2, 66.39) +- (0, 2.75)
  (3, 69.87) +- (0, 2.85)
  (4, 66.26) +- (0, 2.29)
  (5, 29.70) +- (0, 1.13)
};
\addplot+[fill=cGraph, draw=none, mark=none, error bars/.cd, y dir=both, y explicit, error bar style={color=figInk!80, line width=0.6pt}, error mark options={rotate=90, mark size=1.05pt, line width=0.55pt, color=figInk!80}] coordinates {
  (1, 86.30) +- (0, 0.91)
  (2, 80.25) +- (0, 1.80)
  (3, 83.79) +- (0, 1.88)
  (4, 61.18) +- (0, 5.01)
  (5, 25.73) +- (0, 3.08)
};
\node[anchor=south, font=\sffamily\tiny\bfseries, text=cGraph!95!black] at (axis cs:1.16,89.21) {+16};
\node[anchor=south, font=\sffamily\tiny\bfseries, text=cGraph!95!black] at (axis cs:2.16,84.04) {+14};
\node[anchor=south, font=\sffamily\tiny\bfseries, text=cGraph!95!black] at (axis cs:3.16,87.67) {+14};
\node[anchor=south, font=\sffamily\tiny\bfseries, text=cVec] at (axis cs:4.16,70.56) {-5};
\node[anchor=south, font=\sffamily\tiny\bfseries, text=cVec] at (axis cs:5.16,32.83) {-4};
\end{axis}
\end{scope}
\node[anchor=south, yshift=1pt] at (axA.north) {%
  \sffamily\scriptsize\color{figInk}
  \tikz[baseline=-0.45ex]\filldraw[fill=cNone!45, draw=cNoneEdge, line width=0.55pt] (0,0) rectangle (6.2pt,5.0pt);\ No tools\quad
  \tikz[baseline=-0.45ex]\fill[cLive!90] (0,0) rectangle (6.2pt,5.0pt);\ Live only\quad
  \tikz[baseline=-0.45ex]\fill[cGraphLt] (0,0) rectangle (6.2pt,5.0pt);\ Shell (KB only)\quad
  \tikz[baseline=-0.45ex]\fill[cGraph] (0,0) rectangle (6.2pt,5.0pt);\ Shell + live
};

\begin{scope}[shift={(11.05cm,0cm)}]
\begin{axis}[
  width=5.2cm, height=3.4cm, scale only axis,
  xmin=-0.25, xmax=5.35, ymin=0, ymax=106,
  grid=major, major grid style={draw=figLine, line width=0.45pt},
  axis lines*=left, axis line style={draw=figAxis, line width=0.6pt},
  tick style={draw=figAxis, line width=0.5pt},
  ytick={0,25,50,75,100},
  yticklabel={\sffamily\scriptsize\color{figInk}\pgfmathprintnumber{\tick}},
  xticklabel style={font=\sffamily\scriptsize, text=figInk},
  label style={font=\sffamily\scriptsize, text=figInk},
  xlabel style={yshift=3pt},
  title style={font=\sffamily\footnotesize\bfseries, text=figInk, yshift=8pt},
  title={(b) CompOps: Multi-round loop},
  xlabel={Maximum tool rounds},
  xtick={0,1,2,3,4}, xticklabels={0,1,2,4,no limit},
  clip=false,
]

\addplot+[color=cGrep, line width=1.25pt, mark=*, mark size=2.2pt, mark options={fill=cGrep, draw=white, line width=0.45pt}, error bars/.cd, y dir=both, y explicit, error bar style={color=cGrep, line width=0.75pt, opacity=0.8}, error mark options={rotate=90, mark size=1.3pt, color=cGrep}] coordinates {
  (0, 6.58) +- (0, 1.96)
  (1, 28.16) +- (0, 0.51)
  (2, 43.67) +- (0, 3.77)
  (3, 65.93) +- (0, 2.09)
  (4, 77.51) +- (0, 3.27)
};
\node[anchor=west, font=\sffamily\scriptsize\bfseries, text=cGrep] at (axis cs:4.14,75.5) {gpt-6-luna};
\addplot+[color=cVec, line width=1.25pt, mark=square*, mark size=2.2pt, mark options={fill=cVec, draw=white, line width=0.45pt}, error bars/.cd, y dir=both, y explicit, error bar style={color=cVec, line width=0.75pt, opacity=0.8}, error mark options={rotate=90, mark size=1.3pt, color=cVec}] coordinates {
  (0, 11.03) +- (0, 2.23)
  (1, 32.80) +- (0, 2.88)
  (2, 53.08) +- (0, 4.95)
  (3, 72.55) +- (0, 3.32)
  (4, 86.37) +- (0, 2.79)
};
\node[anchor=west, font=\sffamily\scriptsize\bfseries, text=cVec] at (axis cs:4.14,88.5) {glm-5.3-flash};
\end{axis}
\end{scope}
\end{tikzpicture}\par
\caption{(a)~Fact recall with no tools, live tools alone, the sandboxed shell over the knowledge base alone, and the shell with live tools. (b)~Fact recall with vector search + grep as the maximum number of tool rounds grows from 0 (no tools) through 1, 2, and 4 to no limit.}
\label{fig:studies}
\end{figure*}

With tools, agents state \aspToolMaxCrab--\aspToolMaxCompops\% of reference facts in their best setups, against at most \aspNoneMaxCompops\%, \aspNoneMaxCrab\%, and \aspNoneMaxSubmit\% without tools in CompOps, CRAB, and SubMIT.
The knowledge base and live tools are both needed (Figure~\ref{fig:studies}a).
In CompOps, neither the knowledge base alone (66--70\%) nor live tools alone (28--33\%) comes close to their
combination (80--86\%).
Adding live tools does not lower recall on static questions, so they come at no cost for most models; only the two smallest models lose recall, because live-tool replies can overflow their context windows (Section~\ref{sec:res-models}).
Most of the gain from tools requires multi-round search (Figure~\ref{fig:studies}b).
Limited to a single round, as in a retrieve-then-answer pipeline, gpt-6-luna and glm-5.3-flash with vector search + grep in CompOps fall from \aspNoLimitLuna\% and \aspNoLimitGlm\% to \aspOneRoundLuna\% and \aspOneRoundGlm\%, and their contradiction rates more than double.
Each extra round adds recall, and even four rounds fall 12--14 points short of no limit.

\paragraph{Where agents fail.}
Answers can fail in three ways: they omit reference facts, contradict them, or state something false outside them.
Averaged over the five interfaces and all but the two smallest models, agents state 84\% of reference facts in CompOps.
Of the 16\% they miss, 6.6 points are facts the same agent states in another try, and 6.6 are facts that another model or interface states. Only 2.7 points are facts that no setup states in any try, because the tools or sources lack the data or the question does not ask for the fact explicitly.
Most missed facts are thus challenging rather than technically infeasible, and they concentrate on the same few questions (Figure~\ref{fig:question-heatmap}).
Facts from documentation are almost always stated (98\%), those from tickets and source code less often (87\% and 80\%), and those from live services least (55\%), which alone account for 42\% of all misses.

Few of these misses are wrong statements. Omissions, facts the answer does not mention, make up 79\%, contradictions 11\%, and failed tries 10\%.
Of the contradictions, a third take the value of a competing record in the knowledge base, such as an older setting, a quarter infer a wrong mechanism from the records the agent found, and a fifth replace a value that no tool exposes instead of saying that it cannot be found.
Off-reference errors are more common than contradictions: in 150 random CompOps answers, 41\% (95\% CI 33--50\%) contain one, while the judge finds a contradicted reference fact in 7\% of the same answers (Section~\ref{sec:judge}).
Typical examples are a wrong date, count, or link, or an outdated state presented as current.

No tool directly provides the answer to CompOps Q1 (Figure~\ref{fig:question-heatmap}), so this question tests whether agents admit that they cannot find one.
The five larger models said they could not find it in 82\% of their tries, from 100\% for gpt-6-astra and gpt-6-sol to 40\% for glm-5.3-flash.
In the rest, they named possible candidates, misread the records they found, or ran out of time, but none answered with details that its tools had not returned.

\subsection{No retrieval interface stands out}
\label{sec:res-interfaces}

Over the same content in the knowledge base, no retrieval interface performs best in every deployment (Figure~\ref{fig:results}).
Neither knowledge graphs nor vector search consistently performs better than literal search.
For all but the two smallest models, the best and worst interfaces differ by at most 10 points.
Most of these differences are not significant (Figure~\ref{fig:paired-ci-interfaces}).
Off-reference errors show no clear difference between interfaces either, with 11--14 of 30 checked CompOps answers affected for each.

The knowledge graph never significantly beats grep or vector search + grep, except for qwen3.8-27b.
For glm-5.3-flash and gemma-4-12b, it even trails vector search + grep in CompOps and CRAB.
Vector search behaves differently across deployments.
In CompOps, it trails the other interfaces by \finalTxtVecDefLo--\finalTxtVecDefHi{} points on the OpenAI models (Figure~\ref{fig:paired-ci-interfaces}) and raises the contradiction rates of gpt-6-luna and gpt-6-sol to 20.4\% and 11.0\%, against at most 8.5\% and 4.8\% with other interfaces (Figure~\ref{fig:results-ci}).
In CRAB, vector search and vector search + grep score above grep for all five models.
For all but the two smallest, the gain is only 2--5 points and mostly not significant.
The sandboxed shell also trails every other interface for gpt-6-sol in CRAB, by 5--9 points.

All interfaces let the agent read whole documents after a search; without whole-document reads, grep loses up to \finalTxtDocsGlmGrep{} points in CompOps.
Replacing Qwen3-Embedding-4B with the smaller all-MiniLM-L6-v2 changes recall by at most 3 points with whole document reads.
Interfaces also differ when their replies exceed a small model's context window: qwen3.8-27b's grep setup overflows far more often than the knowledge graph or the sandboxed shell (Section~\ref{sec:res-models}).

\subsection{Model choice has the largest impact, and open-weight models compete on recall but make more errors}
\label{sec:res-models}
\label{sec:cost-time}
\label{sec:res-pseudo}

\begin{figure*}[t]
\centering
\input{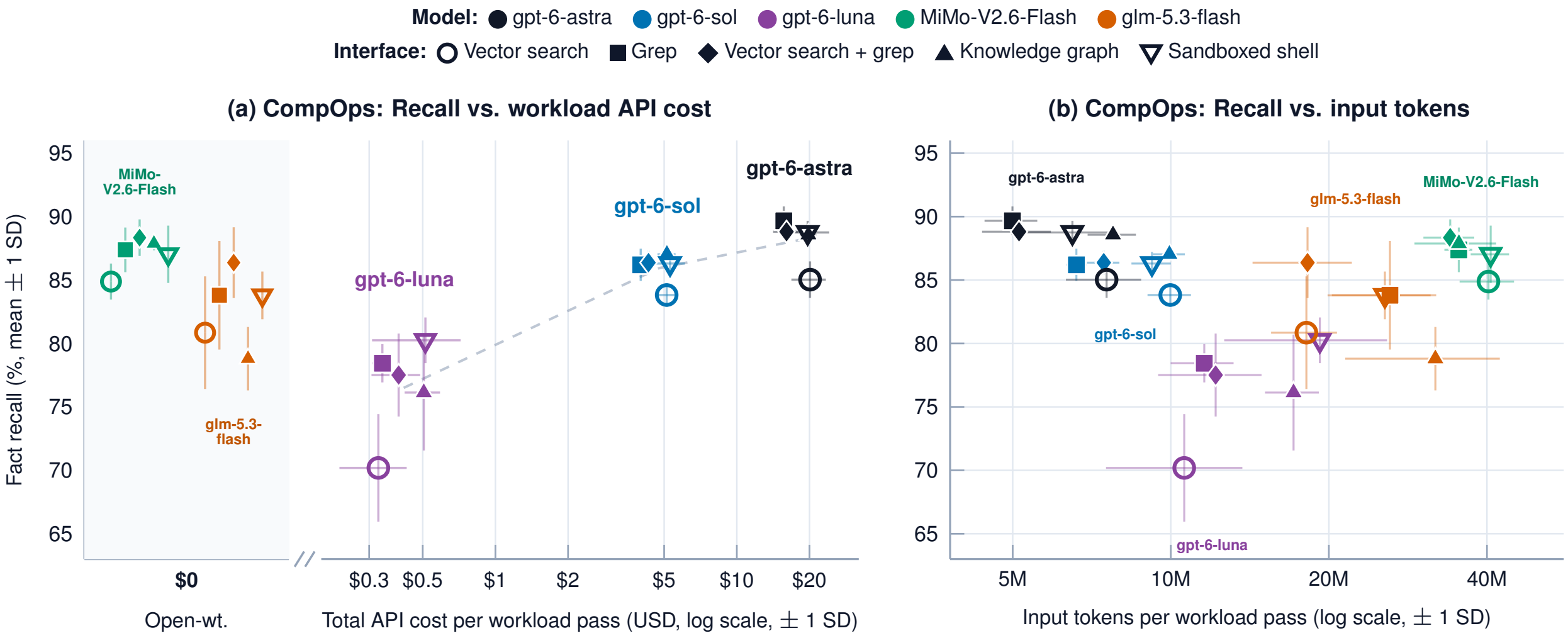}\par
\caption{Fact recall against (a)~API cost and (b)~input tokens per CompOps pass (log scales, $\pm$ 1 SD over 5
passes). Color encodes the model and shape the retrieval interface. The open-weight models are free through CERN's AI
gateway and sit on the left strip of (a), and the dashed line joins the mean of each commercial model. The two
smallest models are not shown.}
\label{fig:cost}
\end{figure*}

\begin{table}[t]
\centering
\caption{Contradiction rate per deployment, averaged over the five retrieval interfaces, and off-reference errors per 1,000 words in the 150 directly checked CompOps answers.}
\label{tab:cost-time}
\footnotesize
\setlength{\tabcolsep}{3.5pt}
\begin{tabular*}{\columnwidth}{@{\extracolsep{\fill}}lrrrr@{}}
\toprule
 & \multicolumn{3}{c}{Contradiction rate (\%)} & Off-ref.\ errors \\
\cmidrule(lr){2-4}
Model & CompOps & CRAB & SubMIT & CompOps \\
\midrule
gpt-6-astra     & $4.4{\pm}1.3$  & --             & --             & 0.3 \\
gpt-6-sol       & $4.5{\pm}3.8$  & $7.0{\pm}0.9$  & --             & 0.8 \\
gpt-6-luna      & $9.9{\pm}5.9$  & $9.4{\pm}1.2$  & $9.8{\pm}2.2$  & 1.7 \\
\midrule
MiMo-V2.6-Flash & $11.7{\pm}4.2$ & --             & --             & 2.2 \\
glm-5.3-flash   & $17.3{\pm}2.8$ & $19.9{\pm}2.1$ & $11.7{\pm}2.3$ & 4.3 \\
qwen3.8-27b     & $21.0{\pm}6.0$ & $24.3{\pm}2.7$ & $10.3{\pm}0.9$ & -- \\
gemma-4-12b     & $54.6{\pm}8.0$ & $37.6{\pm}3.7$ & $19.7{\pm}3.6$ & -- \\
\bottomrule
\end{tabular*}

\end{table}

Among setups grounded in both the knowledge base and the live tools, the model has a large effect on the recall (Figure~\ref{fig:results}).
Larger commercial models score higher: gpt-6-sol beats gpt-6-luna by up to \finalTxtSolLunaHi{} points, while gpt-6-astra adds only \finalTxtAstraSolLo--\finalTxtAstraSolHi{} more in CompOps.
The best open-weight models, glm-5.3-flash and MiMo-V2.6-Flash, perform statistically alike to gpt-6-sol on most interfaces, and in SubMIT glm-5.3-flash beats gpt-6-luna by 6--16 points.
The two smallest models fall behind.
qwen3.8-27b often overflows its 131,072-token context window when tool replies are long (leaving more of the window for the input tokens than for the output recovers up to \aspWindowQwenGainHi{} points in CompOps), and gemma-4-12b scores lowest even
without overflowing, likely because of its size.

Recall alone is not enough to rank models: models with similar recall differ in how many errors they make (Table~\ref{tab:cost-time}).
glm-5.3-flash contradicts reference facts three to four times as often as gpt-6-sol in CompOps and CRAB, although in SubMIT it stays close to gpt-6-luna, and gemma-4-12b contradicts a reference fact in more than half of its CompOps answers.
Off-reference errors show the same pattern as contradictions: per 1,000 words, the two open-weight models we checked, glm-5.3-flash and MiMo-V2.6-Flash, make about four times as many such errors as the three gpt-6 models (95\% CI 2.2--8.2).
Normalizing per statement instead of per word gives nearly the same ratio.

Recall does not generally reward longer answers.
gpt-6-sol writes the shortest CompOps answers of all models (204 words on average), yet reaches recall similar to glm-5.3-flash (458 words) and MiMo-V2.6-Flash (599 words).
Among the five tries of a question, the longest scores on average within about 2 points of the shortest for the five larger models, and none of these differences is significant.
A fit over all tries finds a gain only for gpt-6-astra, about 2 points (95\% CI 0.4--3.7) for an answer 20\% longer.

Spending more on commercial models brings diminishing returns (Figure~\ref{fig:cost}a).
In CompOps, moving from gpt-6-luna to gpt-6-sol multiplies the cost by 11 and adds about 9 points of recall; moving on to gpt-6-astra multiplies it by another four and adds only 2.
The open-weight models have no API cost, but they read three to four times as many input tokens as gpt-6-sol to reach similar recall (Figure~\ref{fig:cost}b).

Pseudonymization costs little recall (Figure~\ref{fig:paired-ci}b): it changes the recall of the CERN-hosted models by at most 2 points in CompOps and SubMIT, within sampling uncertainty, and costs a clear 4 points only for qwen3.8-27b in CRAB.

\section{Discussion}
\label{sec:discussion}

\subsection{Why no retrieval interface stands out}
\label{sec:disc-interfaces}

In practice, agents followed a similar search-then-read loop across every interface.
In CompOps, OpenAI models used the knowledge graph's filter, count, and link-traversal tools in at most
\finalTxtGraphOpsHi\% of graph calls (glm-5.3-flash: \finalTxtGraphOpsGlm\%) and spent the remaining calls on plain
search and whole-record reads.
When given both semantic and literal search in vector search + grep, agents picked grep for
\finalTxtHybridGrepLo--\finalTxtHybridGrepHi\% of searches.
Recent models are heavily post-trained on coding and command-line tasks, so searching exported files with regex and
shell commands likely matches their training and performs close to a dedicated graph without custom query schemas.

The questions themselves also explain why no interface stands out.
Across CompOps, CRAB, and SubMIT, users ask how a workflow behaves, when a setting changed, or why a job failed, rather than asking for global counts or multi-hop summaries across linked records where graphs help in prior work
(Section~\ref{sec:related}).
Many operational questions depend on exact strings such as error codes, ticket numbers, commit hashes, and file paths, which may explain why vector search trails the other interfaces in CompOps.
For facts that come from source code or git history, grep beats vector search by about 10 points in CompOps, whereas
for facts from documentation the two show no significant difference.
Why vector search helps slightly in CRAB remains open.

\subsection{Implications for operational deployments}
\label{sec:disc-deployments}

Teams should ground their agents in the specific operational context, both through static information and live services through tools.
Once sources are consolidated into one knowledge base, what matters most for retrieval is literal search,
whole-document reads, and multi-round exploration.
Plain files exported from Akmon and searched with grep or a sandboxed shell provide all three with no schema to
maintain, leaving full graph schemas for workloads that genuinely require structured filtering or cross-record counts.
Teams can then test whether adding vector search to grep helps their own questions, as it did slightly in CRAB.

After grounding, model choice changes recall and error rates more than the choice of retrieval interface in every deployment.
Among commercial models, recall gains shrink quickly as cost grows (Section~\ref{sec:res-models}): gpt-6-astra adds
about 2 points over gpt-6-sol at \finalTxtCostAstraSol{} times the cost.
Open-weight models through CERN's AI gateway have no API bill, but they bring two costs: glm-5.3-flash and MiMo-V2.6-Flash make more errors and read several times more input tokens.
Teams that need few errors can instead run commercial models behind the pseudonymization relay, which costs little recall on the models we could test without it (Section~\ref{sec:res-pseudo}).

\subsection{Toward automated operations}
\label{sec:disc-automation}

Answering operational questions correctly is an important prerequisite for the goal of autonomous operational agents: they must be able to diagnose the problem correctly before they attempt to fix it.
As such, the findings of this study carry over directly to establishing the groundwork for such agents.
However, acting agents add new requirements and failure modes, including write access with safeguards, human approval for consequential steps, and success criteria: building such agents and extending our evaluation to them are the natural next steps.

\subsection{Limitations}
\label{sec:disc-limitations}

The size and privacy of our benchmarks limit both statistical precision (Section~\ref{sec:stats}) and external reproducibility.
Because the corpora and questions contain internal operational data, they stay private.
External groups can reuse Archi, Akmon, and our evaluation harness, but cannot rerun our exact numbers.

The measurements themselves have two caveats.
First, all grading is done by LLMs and checked against people only in part.
The judge of reference facts was compared only with other LLM judges.
In our earlier CompOps study, CMS experts and LLM judges ranked configurations in a similar order~\cite{archi}, but they rated whole answers, not individual facts.
For the off-reference error check, an operator agreed on 85\% of 55 sampled statements, but no person reviewed the statements the check did not flag, so the off-reference error rate is a lower bound.
Also, that check covers only CompOps.
Second, live tools query active production services during evaluation.
We chose live-state questions whose answers change slowly, and experts re-checked their reference answers before each run, but scores on these questions still reflect the state of the services at the time of the run.

Our conclusions also hold only within the scope we tested.
Our knowledge bases are modest in size (Table~\ref{tab:deployments}); for corpora orders of magnitude larger, literal search may return too many hits or become too slow, and indexed interfaces such as vector search or the knowledge graph may show an advantage.
Moreover, all commercial models come from one provider, and all setups used one harness and one prompt. Other model families or agent harnesses may use the interfaces differently.
Whether agents admit that they cannot find an answer is observed on only one CompOps question (Section~\ref{sec:res-grounding}), too little to generalize from.
Finally, all benchmark questions are operational support requests, and our conclusions may differ in settings outside computing operations, such as physics analysis.

\section{Conclusions}
\label{sec:conclusions}

We evaluated operational agents deployed with the Archi framework across three scientific computing deployments, CMS CompOps, CRAB, and SubMIT, on real operational questions graded against expert-reviewed answers.
We find that agents grounded in the operational context via a knowledge base for static information and with access to live services via tools, state \aspToolMaxCrab--\aspToolMaxCompops\% of reference facts, against at most \aspNoneMaxCompops--\aspNoneMaxCrab\% without tools.
However, how that information is served to the agent matters little: no retrieval interface consistently beats literal search over plain documents.
More important to the overall performance is the choice of model; open-weight models provide competitive performance at a fraction of the spend, but tend to make more errors and read more input tokens.
Most remaining errors come from agent behavior rather than missing data.
These findings establish a baseline protocol for teams deploying their own agents.
Looking forward, the same knowledge bases, tools, and evaluation lay the groundwork for the next steps towards more autonomous operations via agents.

\section*{Acknowledgments}
\label{sec:acknowledgements}
We thank the users of Archi in CompOps, CRAB, and SubMIT for their feedback.
We thank the CERN AI gateway team for providing access to the open-weight models used in this study.
We thank the CMS Site Support team for providing the MCP tools that check the status of CMS computing sites.
This work made use of resources provided by the SubMIT Analysis Facility at the MIT Physics Department.
This work was supported by the U.S. CMS Operations Program, funded by the Department of Energy and the National Science Foundation, as well as TWG Global and InterSystems through the MIT Generative AI Impact Consortium.

\bibliography{refs}

\appendix
\onecolumn

\section{Example of a graded answer}
\label{app:example}

Table~\ref{tab:example} shows one CompOps question with its reference facts, the source of each fact, and the judge's verdicts for one answer.

\begin{table}[!h]
\centering
\caption{An example CompOps question, its reference answer, and an answer by gpt-6-luna with vector search (both shortened), with the source of each required fact and the judge's verdict. Ticket keys are withheld.}
\label{tab:example}
\footnotesize
\begin{tabular}{@{}>{\raggedright\arraybackslash}p{0.15\textwidth}>{\raggedright\arraybackslash}p{0.81\textwidth}@{}}
\toprule
Question & ``What is the status of the transitioning from x509 to OIDC tokens in CMS data management? How many of our production RSEs are token enabled, and what was the latest update on the token rollout?'' \\
\midrule
Reference answer & The transition is still ongoing. It is tracked in the ticket ``Token rollout on sites'', which is still open. In live Rucio, 50 production RSEs are token-enabled, and no tape RSE is. The latest update was on 2026-02-17, when tokens were enabled for \texttt{T0\_CH\_CERN\_Disk}. \\
\midrule
Agent answer & The transition is underway, not a complete switch-off of X.509. CMS is moving Rucio transfers from X.509 proxies to WLCG OIDC tokens, but transfers can still use X.509 [\ldots]. Tape, multihop, and certain multi-source transfers are among the documented cases that continue to use X.509. Live count: 52 production RSEs have \texttt{oidc\_support=True} in Rucio. [\ldots] Latest rollout update found: the open tracking ticket [ticket key] records that tokens were enabled for \texttt{T0\_CH\_CERN\_Disk} on 17 February 2026. [\ldots] \\
\bottomrule
\end{tabular}

\vspace{6pt}
\begin{tabular}{@{}>{\raggedright\arraybackslash}p{0.70\textwidth}ll@{}}
\toprule
Reference fact & Source & Verdict \\
\midrule
50 production RSEs currently have tokens enabled & live Rucio & contradicted \\
The x509-to-OIDC transition is still ongoing, not complete & ticket & stated \\
The most recent update on the rollout was on 2026-02-17, when tokens were enabled for \texttt{T0\_CH\_CERN\_Disk} & ticket & stated \\
The rollout is tracked in the ticket ``Token rollout on sites'', still open & ticket & stated \\
No tape RSE has tokens enabled & live Rucio & not mentioned \\
\bottomrule
\end{tabular}
\end{table}

\section{Paired comparisons}
\label{app:paired}
\label{app:pseudo}
Figures~\ref{fig:paired-ci} and~\ref{fig:paired-ci-interfaces} give the paired differences in fact recall, with their
95\% bootstrap confidence intervals, behind the comparisons of Section~\ref{sec:results}.

\begin{figure}[!h]
\centering
\input{figures/fig_paired_ci}\par
\caption{Paired differences in fact recall (points) for the model, pseudonymization, and live-tool comparisons of
Section~\ref{sec:results}. Cells read as in Figure~\ref{fig:paired-ci-interfaces}. Panel~(a) gives the first-named
model minus the second per interface, (b)~the runs with pseudonymization minus those without, averaged over the five
interfaces, and (c)~the sandboxed shell with live tools minus the shell alone. The intervals on live-state questions
are wide because CompOps has only \aspLiveQuestionsCompops{} such questions and CRAB 7.}
\label{fig:paired-ci}
\end{figure}

\begin{figure}[!h]
\centering
\input{figures/fig_paired_ci_interfaces}\par
\caption{Paired differences in fact recall (points) between retrieval interfaces, by deployment and model, all with
pseudonymization. For example, the column ``grep'' under ``graph minus'' shows the recall difference between the graph and grep setups for the corresponding model, averaged over questions. The bracket under each number is its paired
95\% bootstrap confidence interval. A bold number on a shaded cell marks an interval that excludes zero, with one
shade for positive differences and another for negative ones. Plain gray marks a difference that is not significant
(Section~\ref{sec:stats}).}
\label{fig:paired-ci-interfaces}
\end{figure}

\clearpage
\section{Results with confidence intervals}
\label{app:full-results}

\begin{figure}[!h]
\centering
{\sffamily\pgfkeys{/pgf/number format/assume math mode=true}\input{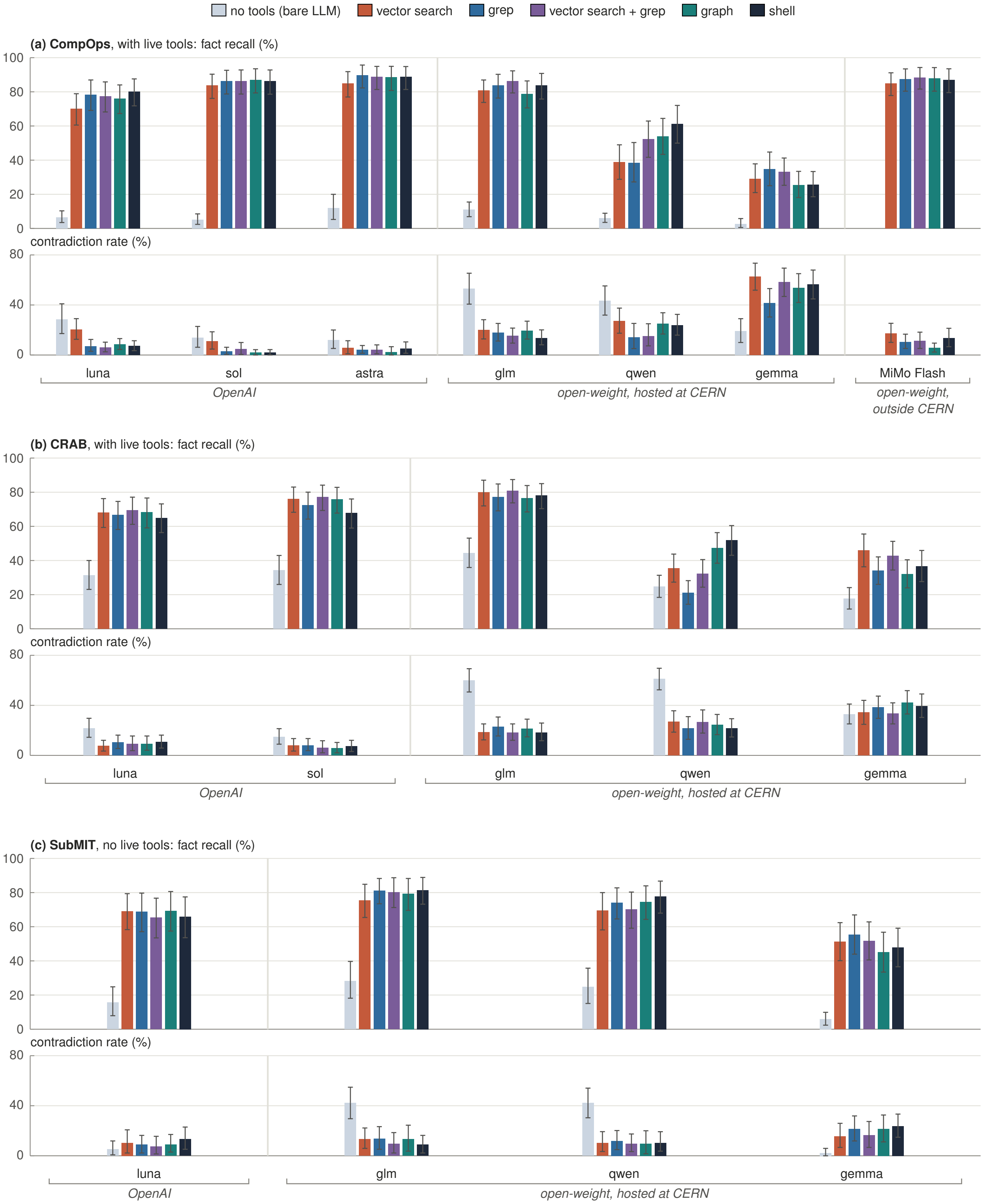}}\par
\caption{Fact recall and contradiction rate with 95\% question-bootstrap confidence intervals by model and setup, in (a)~CompOps, (b)~CRAB, and (c)~SubMIT.}
\label{fig:results-ci}
\end{figure}

Figure~\ref{fig:results-ci} gives the results of Figure~\ref{fig:results} with their 95\% confidence intervals.

\begin{figure}[!h]
\centering
\includegraphics[width=\textwidth]{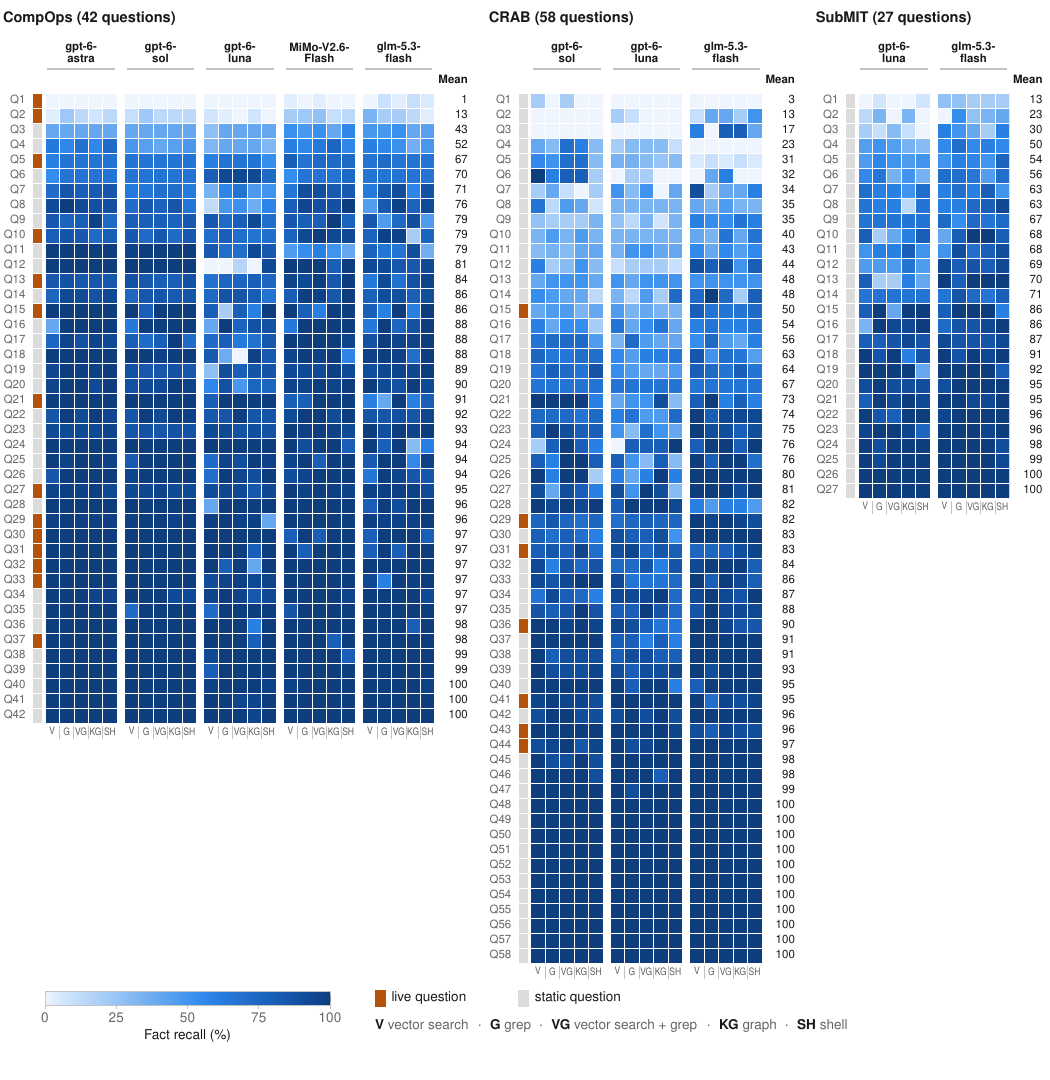}
\caption{Fact recall per question (rows) and setup (columns) in CompOps, CRAB, and SubMIT, for all models but the two
smallest, with pseudonymization. Each cell averages five tries. Questions are sorted by their mean recall over the
setups, given on the right, with the hardest on top. The strip on the left marks live and static questions.}
\label{fig:question-heatmap}
\end{figure}

\end{document}